\documentclass[sigconf]{acmart}

\copyrightyear{2026}
\acmYear{2026}
\setcopyright{cc}
\setcctype{by-nc-nd}
\acmConference[WSDM '27]{Proceedings of the Eighteenth ACM International Conference on Web Search and Data Mining}{February 2027}{TBD}
\acmBooktitle{Proceedings of the Eighteenth ACM International Conference on Web Search and Data Mining (WSDM '27)}
\acmDOI{}

\usepackage{booktabs}
\usepackage{graphicx}
\usepackage{array}
\usepackage{multirow}
\usepackage{makecell}
\usepackage{enumitem}
\usepackage{amsmath}
\usepackage{mathtools}
\usepackage{algorithm}
\usepackage[noend]{algpseudocode}

\newcommand{\wone}{\hat w_1}
\newcommand{\wzero}{\hat w_0}
\newcommand{\chat}{\hat c}

\newsavebox{\fitbox}
\newcommand{\fitmath}[1]{%
  \sbox{\fitbox}{$\displaystyle #1$}%
  \ifdim\wd\fitbox>\dimexpr\linewidth-2.6em\relax
    \resizebox{\dimexpr\linewidth-2.6em\relax}{!}{\usebox{\fitbox}}%
  \else
    \usebox{\fitbox}%
  \fi}

\begin{document}

\title{Beyond the Click Path: Cross-Entry Order Supervision for Conversion Rate Prediction}

\author{Shuli Wang}
\authornote{Corresponding author.}
\affiliation{%
  \institution{Meituan}
  \city{Chengdu}
  \country{China}
}
\email{wangshuli03@meituan.com}

\author{Yinhua Zhu}
\affiliation{%
  \institution{Meituan}
  \city{Chengdu}
  \country{China}
}
\email{zhuyinhua@meituan.com}

\author{Haitao Wang}
\affiliation{%
  \institution{Meituan}
  \city{Chengdu}
  \country{China}
}
\email{wanghaitao13@meituan.com}

\author{Xingxing Wang}
\affiliation{%
  \institution{Meituan}
  \city{Beijing}
  \country{China}
}
\email{wangxingxing04@meituan.com}

\renewcommand{\shortauthors}{Wang et al.}

\begin{abstract}
Conversion rate (CVR) prediction is a core signal for ranking and billing in industrial recommenders.
Current CVR models are supervised inside the click space, yet on multi-entry platforms a click is not a prerequisite for conversion: a user may skip the exposing entry and still buy the item via search, recommendation, or a detail page. We call such an order a \emph{cross-entry order}; it reflects genuine purchase intent, but click-space losses truncate it to a negative.
We propose \textsc{Ceos}, which extends supervision beyond the click space while keeping the serving score inside it. On a shared backbone, an auxiliary head trained on un-clicked exposures is coupled to the click path by a decomposition-consistency loss, so un-clicked orders become positive supervision for the first time; the head is dropped at inference, leaving serving unchanged.
Offline, under an unchanged serving score on business~A (HoME), CEOS lifts pCVR AUC from $0.7812$ to $0.7874$ and cuts its calibration deviation from $2.43\%$ to $1.48\%$; a one-week online A/B test lifts revenue by 2.3--4.1\% and attributed GMV by 3.8--6.6\% across three businesses.
\end{abstract}

\ccsdesc[500]{Information systems~Recommender systems}
\ccsdesc[500]{Information systems~Computational advertising}

\keywords{Conversion Rate Prediction, Cross-Entry Order Supervision, Auxiliary Supervision, Industrial Recommenders}

\maketitle

\section{Introduction}
CVR prediction is a core task in industrial recommenders, serving as a unified signal for ranking and billing. Under click attribution an exposure counts only if it is clicked and the order is credited to it---a settlement rule and only a proxy for interest. On multi-entry platforms a user may skip the exposing entry and still buy via search, recommendation, or a detail page; we call this a \emph{cross-entry order}. It reflects genuine interest yet gets no positive supervision from click-chain models such as ESMM \cite{esmm}, whose conversion tower trains only on clicked exposures.

\begin{figure}[t]
\centering
\includegraphics[width=0.62\columnwidth]{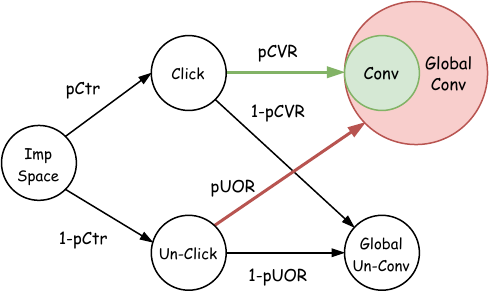}
\caption{The CEOS chain.}
\label{fig:chain}
\Description{A four-node tree over one exposure: pCTR to a click and $1-\mathrm{pCTR}$ to an un-click, pCVR and $1-\mathrm{pCVR}$ from the click to globally converted and unconverted outcomes, and pUOR and $1-\mathrm{pUOR}$ from the un-click, with the un-clicked-to-converted path highlighted.}
\end{figure}

Crossing click and order status over one exposure yields four cells: $(1,1)$ is trusted and positive; $(1,0)$ and $(0,0)$ are negative under any attribution rule; the defect is the un-clicked-but-ordered $(0,1)$, which the click-space target labels $0$. Indeed, the credited label factorizes as $Y=C\cdot Z$ (Figure~\ref{fig:chain}), so a loss on clicked exposures assigns $(0,1)$ and $(0,0)$ the same target: a real order becomes indistinguishable from no behavior. Such models see only the orders attribution keeps---one in seven for business~A (Table~\ref{tab:dataset})---and under-rank strong cross-entry intent. The defect is purely supervision: driving the $(0,1)$ score down is correct for settlement, but $Z$ is never used as a positive.

Splitting the exposure-space order rate by click occurrence makes the missing term explicit:
\begin{equation}
\begin{split}
\underbracket{P(Z{=}1\mid E)}_{\text{pEOR}}=\ &\underbracket{P(C{=}1\mid E)}_{\text{pCTR}}\cdot\underbracket{P(Z{=}1\mid C{=}1,E)}_{\text{pCVR}}\\
&+\underbracket{P(C{=}0\mid E)}_{\text{$1-\mathrm{pCTR}$}}\cdot\underbracket{P(Z{=}1\mid C{=}0,E)}_{\text{pUOR}}
\end{split}
\label{eq:intro-decomp}
\end{equation}

pEOR is the \emph{exposure-space order rate} and pUOR the \emph{un-clicked order rate}. The first addend is pCTCVR; the second, the joint probability of an order without a click, is pUCTCVR, so Eq.~\eqref{eq:intro-decomp} reads $\mathrm{pEOR}=\mathrm{pCTCVR}+\mathrm{pUCTCVR}$. Disjoint and exhaustive cells make the second addend part of the target the click chain never estimates, not a bias inside the click space, whatever the click--order correlation; and as a rate over orders rather than an attributed conversion, pUOR assumes nothing about attribution.

\textsc{Ceos} brings that term into training while keeping the serving score inside the click space: on a shared backbone it places a click head $\chat$ over all exposures, a conversion main head $\wone$ on clicked exposures, and an \emph{un-clicked-path auxiliary head} $\wzero=P(Z{=}1\mid C{=}0,E)$ on the rest, coupled by a decomposition-consistency loss (Eq.~\eqref{eq:intro-decomp}). Serving still outputs $\chat\cdot\wone$---identical in form to ESMM, a drop-in replacement for any existing chain---while $\wzero$ is discarded at inference. Our contributions are:

\begin{itemize}[leftmargin=*, topsep=0pt, partopsep=0pt]
\item \textbf{An exhaustive decomposition.} We factorize the order rate over exposures into a click path and an un-clicked path (Eq.~\eqref{eq:intro-decomp}) and show that the click chain estimates only the former; no re-weighting inside the click space recovers the latter.
\item \textbf{An auxiliary head that turns un-clicked orders into positives.} $\wzero$ is trained on $C{=}0$ with label $Z$, so $(0,1)$ samples become positives for the first time at no extra inference cost; its signal reaches the serving score through the shared representation, with consistency acting as a calibrator.
\item \textbf{Evidence under an unchanged serving definition.} On industrial multi-business logs CEOS gains \textbf{$+0.0062$} pCVR AUC and cuts pCVR calibration error by \textbf{0.95} points (business~A, HoME), and a one-week A/B test lifts attributed GMV by \textbf{3.8--6.6\%} across three businesses; the shared backbone carries \textbf{$+0.0047$} of the gain and the consistency term \textbf{$+0.0015$}, while clicks-only supervision leaves \textbf{$+0.0011$}, inside seed noise (Section~\ref{sec:ablation}).
\end{itemize}

\section{Related Work}
\textbf{Click-chain CVR.} ESMM \cite{esmm} and successors differ only in how the click-space label is repaired: ESMM2 \cite{esm2} decomposes post-click behavior, ESCM2 \cite{escm2} corrects click-to-conversion selection, delayed-feedback methods \cite{esdfm,defer} reassign labels over the maturity window, and HM3 \cite{hm3} borrows strength from micro-level behavior. All share one premise---supervision is instantiated only on $C{=}1$ exposures---so an order outside the target entry has no representation to attach to; our second addend is a term never estimated, not a bias to correct.

\textbf{Multi-task, multi-scenario, and attribution.} MMoE \cite{mmoe}, PLE \cite{ple}, STAR \cite{star} and PEPNet \cite{pepnet} arbitrate interference among tasks or scenes that each own labeled samples; our second term is an unlabeled part of the primary task's outcome, hence a head trained then discarded rather than a gate. Multi-attribution learning (MAL) \cite{mal} trains on labels of several attribution mechanisms (first-click, last-click, linear, data-driven) and aggregates them with a shared learner. Every mechanism redistributes credit among \emph{clicked} touchpoints; an un-clicked order is not a low-credit touchpoint but none at all. MAL thus splits credit inside the click path, whereas CEOS adds the outcome the click path cannot represent.

\section{Method}
\begin{figure}[t]
\centering
\includegraphics[width=0.9\columnwidth]{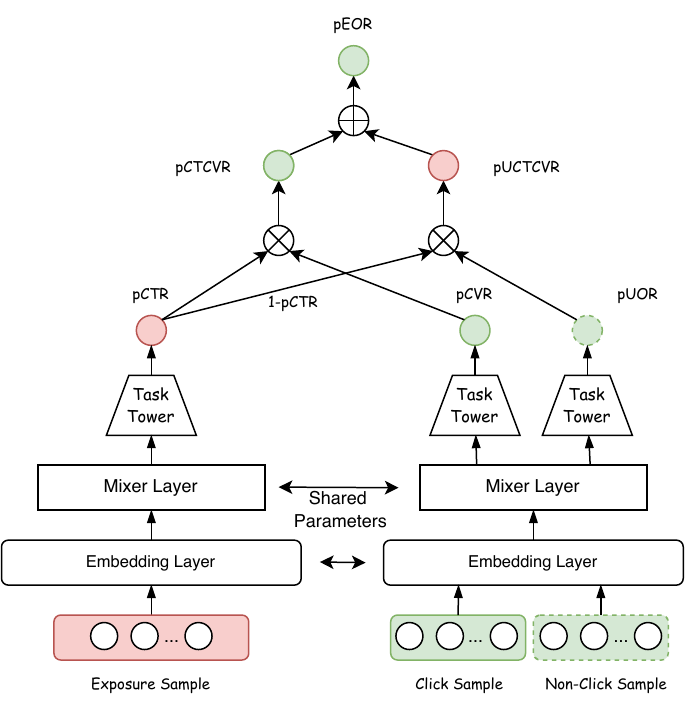}
\caption{CEOS architecture.}
\label{fig:arch}
\Description{A two-tower model sharing embedding, mixer and task-tower stacks: exposure, click and non-click samples feed pCTR, pCVR and pUOR task towers, whose outputs are combined into pCTCVR, pUCTCVR and pEOR.}
\end{figure}

CEOS changes only the training recipe: online the score remains $\widehat{\mathrm{pCTCVR}}=\chat(x)\cdot\wone(x)$, identical to ESMM (Figure~\ref{fig:arch}). The three heads are trained jointly by Eq.~\eqref{eq:loss}, and the auxiliary head never participates in inference.

\subsection{Notation, Objective, and Starting Point}
\label{sec:notation}

\textbf{Notation.} Let $\mathcal S$ be the entries a user visits within the attribution window, with click set $\mathcal C=\{c_i\}_{i\in\mathcal S}$ ($c_i{=}1$: the exposed item is clicked in entry $i$) and order set $\mathcal O=\{o_i\}_{i\in\mathcal S}$ ($o_i{=}1$: ordered in entry $i$), the latter defined platform-wide. An order is an item-level fact, so at most one $o_i$ is $1$; we keep the set form because attribution is entry-indexed. We use only the scalar projections $C:=c_1\in\{0,1\}$ (click in the target entry) and $Z:=\mathbf 1\{\textstyle\sum_i o_i>0\}\in\{0,1\}$ (order in \emph{any} entry), and never model $p(\mathcal O)$ itself.

\textbf{Samples and labels.} A sample is a tuple $(C,Z)$: $(1,1)$ trusted order, $(0,1)$ un-clicked-but-ordered (the key cell), $(1,0)$ clicked-not-converted, $(0,0)$ no behavior; $(0,1)$ is the ordinary case $o_i{=}1$ for some $i\neq1$ with $c_1{=}0$, not a contradiction. $C$ is only a routing label: un-clicked exposures also train, and $C$ is not a scoring input; $A:=C\wedge Z$ is derived and used only to define the rule.

\textbf{Objective (unchanged).} Settlement requires the exposure to be clicked \emph{and} the order attributed to the current scenario. With $A:=C\wedge Z$ (a single-exposure simplification of last-click attribution; the method consumes only $C,Z$), the target event is $\{C{=}1,Z{=}1\}$ and the serving score keeps its form:
\begin{equation}
\fitmath{\boxed{\mathrm{pCTCVR}(x)=P(C{=}1\mid E{=}1,x)\cdot P(Z{=}1\mid C{=}1,E{=}1,x)}}
\label{eq:objective}
\end{equation}
keeping recall, coarse ranking, bidding and settlement untouched; CEOS is therefore a drop-in replacement.

\textbf{Starting point.} Conditioned on exposure $x$, Eq.~\eqref{eq:intro-decomp} reads $\mathrm{pEOR}(x)=\mathrm{pCTCVR}(x)+\mathrm{pUCTCVR}(x)$, with $\mathrm{pUCTCVR}=(1-\mathrm{pCTR})\cdot\mathrm{pUOR}$. The click chain estimates the first addend; the second---especially its $(0,1)$ samples---has no positive-supervision outlet. CEOS trains it through an auxiliary head (Section~\ref{sec:heads}) coupled to the same identity by a consistency loss (Section~\ref{sec:loss}), so the order signal reaches the serving score through the shared representation. No sample is added: what differs from ESMM is the label on $C{=}0$ rows, where the joint objective reduces to $C\cdot Z{=}0$ and discards $Z$.

\textbf{Degeneration.} As every order is clicked in the entry that exposed it, the second term vanishes and the auxiliary head has no positives; as $\lambda_0,\lambda_{\mathrm{dec}}\to0$ the loss coincides with ESMM, so CEOS is a strict superset of the existing chain.

\subsection{Two Heads on a Shared Backbone}
\label{sec:heads}

\textbf{Click tower} (all exposures): $\chat(x)=P(C{=}1\mid E{=}1,x)=\sigma\big(g_C(h_C)\big)$, $h_C=f_C(x)$; label $C$.

\textbf{Conversion tower} (shared backbone $h_T=f_T(x)$, two heads):
\begin{equation}
\begin{split}
\wone(x)&=P(Z{=}1\mid C{=}1,E{=}1,x)=\sigma\big(g_1(h_T)\big)\\
\wzero(x)&=P(Z{=}1\mid C{=}0,E{=}1,x)=\sigma\big(g_0(h_T)\big)
\end{split}
\label{eq:heads}
\end{equation}
The main head $\wone$ estimates pCVR on $C{=}1$ and the auxiliary head $\wzero$ estimates pUOR on $C{=}0$; both use label $Z$, so $(0,1)$ samples become positives for the first time. The heads share $h_T$ and couple to $\chat$ via $\mathcal L_{\mathrm{dec}}$ (Section~\ref{sec:loss}); serving uses $\chat\wone$, so only $\chat,\wone$ are needed online.

\subsection{Training Objective and Mechanistic Hypothesis}
\label{sec:loss}

We minimize the following, where annotations mark each term's sample set:
\begin{equation}
\begin{split}
\mathcal L=\ &\underbracket{\mathrm{BCE}(C,\chat)}_{\text{all}}+\lambda_1\underbracket{\mathrm{BCE}(Z,\wone)}_{\text{$C{=}1$}}+\lambda_0\underbracket{\mathrm{BCE}(Z,\wzero)}_{\text{$C{=}0$}}\\
&+\lambda_{\mathrm{dec}}\underbracket{\mathrm{BCE}\big(Z,\ \chat\wone+(1-\chat)\wzero\big)}_{\text{all}}+\lambda_R R(\theta)
\end{split}
\label{eq:loss}
\end{equation}

\textbf{Two channels.} The serving score reads only $\chat$ and $\wone$, so cross-entry supervision can reach it in exactly two ways: through the explicit gradient of $\mathcal L_{\mathrm{dec}}$ (\emph{channel~1}), or through the shared backbone $h_T$ that both order heads read (\emph{channel~2}).

\textbf{Channel 1 is calibration, not routing.}
With $\hat p:=\chat\wone+(1-\chat)\wzero$, $\mathcal L_{\mathrm{dec}}=\mathrm{BCE}(Z,\hat p)$ has gradients
\begin{equation}
\begin{split}
\frac{\partial\mathcal L_{\mathrm{dec}}}{\partial \wone}&=\hat c\,(\hat p-Z),\qquad \frac{\partial\mathcal L_{\mathrm{dec}}}{\partial \wzero}=(1-\hat c)\,(\hat p-Z)\\
\frac{\partial\mathcal L_{\mathrm{dec}}}{\partial \chat}&=(\wone-\wzero)\,(\hat p-Z)
\end{split}
\label{eq:grad}
\end{equation}
(up to $\partial_{\hat p}\mathrm{BCE}=\hat p-Z$). On a $(0,1)$ sample $\hat p\approx0$ while $Z{=}1$, but the gradient to $\wone$ is scaled by $\hat c\approx0$: correction flows into $\wzero$ (weight $1-\hat c\approx1$), not the serving head; on a $(1,0)$ sample it acts on $\wone$ at full weight. Only $\chat$ carries a weight $\wone-\wzero$ that vanishes in neither cell, so $\mathcal L_{\mathrm{dec}}$ feeds order-level signal to the click head and enforces Eq.~\eqref{eq:intro-decomp}: calibration, not routing. Channel~2 is indirect by construction: only $C{=}0$ samples train $\wzero$, so any effect on $\wone$ must travel through $h_T$. Section~\ref{sec:ablation} isolates both.

\section{Experiments}
\label{sec:exp}

\subsection{Experimental Setup}
\label{sec:setup}

\textbf{Data.}
Production logs from an industrial platform (target-scenario exposures plus platform-wide orders, temporally split), one exposure per row, each sample $(E,C,Z,A)$; features cover user, item, target scenario, and time. Only target-scenario exposures train; other scenarios enter only through $Z$ and $A$.

\textbf{Multi-business logs.}
We train on three production businesses sharing one logging schema but differing in scale and in how much order evidence lies beyond the click boundary. Table~\ref{tab:dataset} lists daily exposures and the positive expansion $(0,1)/(1,1)$ CEOS recovers: a factor of $r\times$ means attribution keeps only $1/(r{+}1)$ of all orders as positives, so business~A trains on one order in seven.

\begin{table}[t]
\centering
\setlength{\tabcolsep}{12pt}
\footnotesize
\caption{Multi-business logs: daily exposure volume and the positive-supervision expansion $(0,1)/(1,1)$ CEOS recovers.}
\label{tab:dataset}
\begin{tabular}{lccc}
\toprule
Business & A & B & C \\
\midrule
Daily exposures & 30M & 400K & 170K \\
Expansion ($\times$) & 6.1 & 4.2 & 5.7 \\
\bottomrule
\end{tabular}
\end{table}

\textbf{Backbones and objectives.}
CEOS changes the supervision objective, not the architecture, so the fair contrast keeps the backbone fixed and trains it twice. We cross three multi-task backbones---MMoE \cite{mmoe}, PLE \cite{ple}, and HoME \cite{home}---with two objectives: the ESMM chain ($\mathrm{pCTCVR}=\mathrm{pCTR}\times\mathrm{pCVR}$, conversion tower trained on clicked exposures only) and CEOS. Every pair shares data, features, and hyper-parameters, so the gap isolates the objective.

\textbf{Metrics.}
The served score is $\chat\wone$, so the primary metric is click-space \textbf{pCVR} $=P(Z{=}1\mid C{=}1,E)$ AUC---the space we also calibrate via $\mathrm{PCOC}=\sum_{C{=}1}\hat w_1/\sum_{C{=}1}Z$ over clicks, reported as $|\mathrm{PCOC}-1|$ (\%, lower is better). Every metric is one both objectives produce, so no comparison rests on a quantity ESMM does not estimate; the extra supervision is audited on the head that consumes it (its AUC on held-out $C{=}0$ exposures, Section~\ref{sec:ablation}). Since the deployed score is \textbf{pCTCVR} $=P(C{=}1,Z{=}1\mid E)$, we also report GAUC on pCTCVR and pCVR. Offline numbers are absolute or deltas in AUC units; online ones are relative.

\textbf{Implementation details.}
Attribution window $W{=}7$ days with one re-scoring pass; $\lambda_1{=}1$, $\lambda_0{=}0.5$, $\lambda_{\mathrm{dec}}{=}0.3$, $L_2$ at $10^{-6}$. Sparse ids are embedded at 32 dimensions, dense features bucketized into 64 bins and embedded at 8. Backbone: three 512-256-128 ReLU layers, 8 experts (MMoE, PLE) or 4 task blocks (HoME), order heads of 64 units. Adam ($10^{-3}$, cosine decay), batch 4096, 30 training days, day 31 for validation, early stopping on pCVR AUC with patience~2; hyper-parameters are tuned on 10\% of business~A and transferred unchanged to B and C. Entries are means over three seeds (std $<4\times10^{-4}$ AUC, $0.06$ $|\mathrm{PCOC}-1|$), so every gap exceeds $3\sigma$. A pair trains in 3.1 GPU-hours on one A100; inference is $1.00\times$ ESMM in FLOPs since $\wzero$ and $g_0$ are dropped.

\subsection{RQ0: Premise Audit}
\label{sec:rq0}

Before comparing, we audit the premise: (i) the positive expansion in Table~\ref{tab:dataset} sets the $(0,1)$ share and its fraction among positives; (ii) $\kappa$ measures the click rate among ordered exposures relative to all exposures ($\kappa{=}0$: independence), the premise of Section~\ref{sec:loss}; (iii) label maturity by reporting delay $t$ bounds delayed feedback. Small (i) or $|\kappa|$ far from zero lowers the expected gain. On business~A only one order in seven is attributed (Table~\ref{tab:dataset}), and 86\% of positive cells are $(0,1)$ (B: 81\%, C: 85\%); $\kappa$ is small and positive, so $\chat$ is informative about $Z$ while a click remains unnecessary; labels are 99.1\% final at day~7, leaving little delayed-feedback noise.

\subsection{RQ1: Main Results}
\label{sec:main}

\begin{table}[t]
\centering
\setlength{\tabcolsep}{3pt}
\footnotesize
\caption{Click-space pCVR AUC---the space the score is served from---and its $|\mathrm{PCOC}-1|$ (\%; lower is better): each backbone trained with the ESMM and with the CEOS objective, everything else fixed; better per backbone in \textbf{bold}.}
\label{tab:main}
\resizebox{\columnwidth}{!}{%
\begin{tabular}{lcccccc}
\toprule
Business & \multicolumn{2}{c}{A} & \multicolumn{2}{c}{B} & \multicolumn{2}{c}{C} \\
\cmidrule(lr){2-3}\cmidrule(lr){4-5}\cmidrule(lr){6-7}
Model & CVR AUC & PCOC (\%) & CVR AUC & PCOC (\%) & CVR AUC & PCOC (\%) \\
\midrule
MMoE + ESMM & 0.7741 & 2.86 & 0.7388 & 3.47 & 0.7686 & 3.18 \\
MMoE + CEOS & \textbf{0.7799} & \textbf{1.71} & \textbf{0.7439} & \textbf{2.24} & \textbf{0.7739} & \textbf{1.94} \\
\cmidrule(lr){1-7}
PLE + ESMM & 0.7776 & 2.71 & 0.7421 & 3.31 & 0.7718 & 3.05 \\
PLE + CEOS & \textbf{0.7836} & \textbf{1.62} & \textbf{0.7474} & \textbf{2.13} & \textbf{0.7773} & \textbf{1.86} \\
\cmidrule(lr){1-7}
HoME + ESMM & 0.7812 & 2.43 & 0.7457 & 3.12 & 0.7754 & 2.92 \\
HoME + CEOS & \textbf{0.7874} & \textbf{1.48} & \textbf{0.7512} & \textbf{2.02} & \textbf{0.7811} & \textbf{1.79} \\
\bottomrule
\end{tabular}}
\end{table}

CEOS beats ESMM on the same backbone in every business: pCVR AUC rises by 0.0051--0.0062 and the PCOC deviation falls by 0.9--1.3 points (Table~\ref{tab:main}), improving ranking and calibration at once. GAUC gains average $+0.007$/$+0.007$ on pCTCVR/pCVR (MMoE); on business~A with HoME the baselines $0.7266$/$0.7683$ become $0.7337$/$0.7757$. Backbone ordering is preserved (HoME $>$ PLE $>$ MMoE). The gain is the footprint of the shared order backbone: ESMM fits $\wone$ on the orders attribution keeps---one in seven (Table~\ref{tab:dataset})---a noisy level, whereas CEOS estimates it from all orders and pins the composition through $\mathcal L_{\mathrm{dec}}$.
The click tower is a bystander: same samples, features, and loss weight; $\mathcal L_{\mathrm{dec}}$ adds only the gradient $(\wone-\wzero)(\hat p-Z)$, which vanishes once the decomposition holds. On business~A (HoME) pCTR stays within seed noise (AUC $0.7934\to0.7935$, $|\mathrm{PCOC}-1|$ $1.9\%\to1.8\%$).

\subsection{RQ2: Where Does the Gain Come From?}
\label{sec:ablation}

Against ESMM, CEOS differs in four ways at once---an extra head, positives on $C{=}0$, a consistency term, and a shared order backbone---and any one could carry the gain alone. Table~\ref{tab:ablation} removes them one at a time on business~A with HoME, so the gap cannot be a weak base: Group A leaves one channel of Section~\ref{sec:loss} in place, Group B keeps every count intact and destroys only the label signal, and Group C keeps every count and drops only the cross-entry content.
\begin{table}[t]
\centering
\setlength{\tabcolsep}{3pt}
\footnotesize
\caption{Ablations on business~A, HoME backbone; click-space pCVR AUC (the served space) and $|\mathrm{PCOC}-1|$ (\%). $\Delta$AUC vs.\ HoME + ESMM (pCVR 0.7812, pCTCVR 0.7349, PCOC 2.43), in points; best in \textbf{bold}.}
\label{tab:ablation}
\resizebox{\columnwidth}{!}{%
\begin{tabular}{llcccc}
\toprule
Group & Variant & CVR AUC & $\Delta$AUC & $\Delta$AUC$_{\mathrm{pCTCVR}}$ & PCOC (\%) \\
\midrule
A & CEOS w/o $\mathcal L_{\mathrm{dec}}$ & 0.7859 & $+0.0047$ & $+0.0044$ & 1.64 \\
A & CEOS w/o shared backbone & 0.7823 & $+0.0011$ & $+0.0010$ & 2.31 \\
B & Auxiliary head, $Z$ permuted within $C{=}0$ & 0.7818 & $+0.0006$ & $+0.0006$ & 2.19 \\
C & Duplicate $C{=}1$ positives to the same count & 0.7825 & $+0.0013$ & $+0.0016$ & 2.09 \\
\midrule
\textbf{CEOS} (full) & & \textbf{0.7874} & \textbf{+0.0062} & \textbf{+0.0059} & \textbf{1.48} \\
\bottomrule
\end{tabular}}
\end{table}

Group~A leaves one channel: without the shared backbone only channel~1 survives, clicks-only $\wone$ giving the deviation back (2.31) and $+0.0011$ AUC---inside the seed spread; without $\mathcal L_{\mathrm{dec}}$ only channel~2 survives, keeping calibration (1.64) and most of the gain ($+0.0047$). Losing $\mathcal L_{\mathrm{dec}}$ costs $0.0015$ and the backbone $0.0051$; the two sum to $0.0066$ against the full model's $0.0062$ over ESMM (residual $-0.0004$), so neither channel hides the other's gain. The backbone-only variant keeps $0.79$ of the $0.95$-point drop and consistency-only keeps $0.12$, matching the $\hat c\approx0$ scaling of Eq.~\eqref{eq:grad}. A prior-matched null (permuting $Z$ within $C{=}0$, preserving counts, architecture, and losses, destroying only the $x\!\leftrightarrow\!Z$ association) retains $+0.0006$ (10\% of the gain, 2.19 calibration), the worth of a head knowing only the base rate. Duplicating $C{=}1$ positives keeps association and count but drops cross-entry content ($+0.0013$; 2.09). The gain thus comes from supervision the click objective labels $0$, not missing information, and is learnable: the auxiliary head reaches $0.7436$ AUC on held-out $C{=}0$ exposures vs.\ $0.7698$ for a same-size $C{=}1$ head.

\subsection{RQ3: Online Experiment (A/B Design)}
\label{sec:online}

A one-week A/B test replaces the online pCTCVR with $\chat\cdot\wone$ trained by CEOS; the score form matches the control's, so only the training recipe differs. Each business runs a 5\%\,/\,5\% user-level split for seven days after a one-day burn-in; at $\alpha{=}0.05$ (two-sided) and 80\% power the MDE is 0.9\% on revenue, below every lift. Revenue rises by 2.3--4.1\% and attributed GMV by 3.8--6.6\% (attribution-based, not the incremental lift of a holdout design \cite{vtc}), with serving untouched and $|\mathrm{PCOC}-1|$ down 0.9--1.1 points (Table~\ref{tab:online}). Bucketing users by historical $(0,1)$ share shows the mechanism: on business~A revenue lift is $+1.1\%$, $+1.9\%$, $+3.4\%$ from bottom to top tercile, the top carrying 61\%; GMV@7d is $+2.6\%$ and repurchase $+0.9$pp.

\begin{table}[t]
\centering
\setlength{\tabcolsep}{7pt}
\footnotesize
\caption{Online A/B over one week: lift vs.\ the \emph{deployed} ESMM control (not Table~\ref{tab:ablation}'s offline baseline); $|\mathrm{PCOC}-1|$ (\%) ctrl$\to$CEOS.}
\label{tab:online}
\setlength{\tabcolsep}{4pt}
\begin{tabular}{lccc}
\toprule
Business & Revenue & Attributed GMV & $|\mathrm{PCOC}-1|$ ctrl$\to$CEOS \\
\midrule
A & +2.3\% & +6.6\% & 2.4$\to$1.5 \\
B & +4.1\% & +3.8\% & 3.1$\to$2.0 \\
C & +3.9\% & +5.2\% & 2.9$\to$1.8 \\
\bottomrule
\end{tabular}
\end{table}

\section{Conclusion}
CEOS changes one thing in an ESMM chain: it stops discarding the orders that attribution cannot credit. An auxiliary head trained on the un-clicked exposures turns those $(0,1)$ rows into positives, and a decomposition-consistency term ties the three heads to the identity that defines the target, so the signal reaches the served score through the shared order backbone. Serving is untouched---same score, same FLOPs, same pipeline. The ablation prices the gain: $+0.0062$ pCVR AUC on business~A, of which the backbone carries $+0.0047$ and the consistency term $+0.0015$, while clicks-only supervision leaves $+0.0011$, inside the seed spread. Two consequences: the headroom is readable before training from the positive-supervision expansion and $\kappa$ on the logs, and as every order becomes a click in the entry that exposed it, the added path empties and CEOS reduces to its baseline. Weakening the evidence further (returns, add-to-cart, repeat visits) is the next step.

\bibliographystyle{ACM-Reference-Format}
\bibliography{main}

\end{document}